\documentclass[lettersize,journal]{IEEEtran}
\usepackage{amsmath,amsfonts}
\usepackage{algorithmic}
\usepackage{algorithm}
\usepackage{array}
\usepackage[caption=false,font=normalsize,labelfont=sf,textfont=sf]{subfig}
\usepackage{textcomp}
\usepackage{stfloats}
\usepackage{url}
\usepackage{verbatim}
\usepackage{cite}
\usepackage[pdftex]{graphicx}
\usepackage{booktabs}
\usepackage{cite}
\usepackage{multicol}
\usepackage{multirow}
\usepackage{tabularx}
\usepackage{threeparttable}
\usepackage{xcolor}
\usepackage{pifont}
\usepackage{float}
\usepackage{makecell}

\begin{document}

\title{PredSAC: Predictive Tree-based Spectral- and Surface-Aware Geometry and Reflectance Compression for LiDAR Point Clouds}
\author{Chang Sun, Hui Yuan,~\IEEEmembership{Senior Member,~IEEE,} Tian Guo, Zhengxin Li,  Raouf Hamzaoui,~\IEEEmembership{Senior Member,~IEEE,} Sam Kwong ~\IEEEmembership{Fellow,~IEEE} 
\vspace{-0.8cm}
\thanks{This work was supported in part by the National Natural Science Foundation of China under Grants 62571303.
\textit{(Corresponding author: Hui Yuan.)}}
\thanks{Chang Sun, Hui Yuan, Tian Guo and Zhengxin Li are with the School of Control Science and Engineering, Shandong University, Jinan 250061, China, and also with the Key Laboratory of Machine Intelligence and System Control, Ministry of Education, Jinan 250061, China. Hui Yuan is also with the Shandong Key Laboratory of Intelligent Communication and Sensing-Computing Integration (e-mail: huiyuan@sdu.edu.cn).}
\thanks{Raouf Hamzaoui is with the School of Engineering, Infrastructure and Sustainability, De Montfort University, LE1 9BH Leicester, U.K.}
\thanks{Sam Kwong is with the School of Data Science, Lingnan University, Hong Kong, SAR, China.}
}
\markboth{Journal of \LaTeX\ Class Files,~Vol.~14, No.~8, August~2021}%
{Shell \MakeLowercase{\textit{et al.}}: A Sample Article Using IEEEtran.cls for IEEE Journals}

\maketitle

\vspace{-3cm} 
\begin{abstract}
Predictive tree-based coding has shown strong rate-distortion (RD) performance for LiDAR point cloud compression. However, current approaches rely only on spatial-domain analysis for prediction. We propose PredSAC, a predictive tree-based framework for joint geometry and reflectance compression that uses spectral-aware and surface-aware probability modelling. For geometry compression, we introduce a wavelet-based spectral feature extraction module that captures frequency-domain variations of contextual points and use it in an RD-optimized predictive codec to predict point coordinates and estimate the probability distribution of prediction residuals for entropy coding. For reflectance compression, we design a context- and region-aware lossless codec that combines wavelet-based contextual features with local surface properties derived from principal component analysis (PCA) to estimate reflectance probabilities more accurately. Experiments on the \textit{SemanticKITTI} and \textit{Ford} datasets show that PredSAC outperforms the latest G-PCC test model TMC13 v31.0 and representative learning-based methods. Compared with TMC13 v31.0, PredSAC achieves D1-PSNR BD-rate reductions of 31.5\% on \textit{SemanticKITTI} and 11.5\% on \textit{Ford} for geometry compression. For lossless reflectance compression, it achieves bitrate reductions of 26.68\% on \textit{SemanticKITTI} and 11.16\% on \textit{Ford} compared with RAHT in TMC13 v31.0.

\end{abstract}


\section{Introduction}
\IEEEPARstart{L}{iDAR} has been widely used in autonomous driving \cite{1}, robotics navigation \cite{2}, and geographic information systems \cite{3}, due to its high accuracy, long sensing range, and robustness. As shown in Fig. 1, a LiDAR sensor consists of multiple laser emitters arranged at different elevation angles. Each emitter scans the environment at predefined azimuth angle intervals, measures the distance to objects using the time of flight of the reflected laser pulses, and estimates surface reflectance from the intensity of the returned signals. The measured distances and scanning angles determine the spherical coordinates of each point, which are then converted into Cartesian coordinates to form a LiDAR point cloud (LPC). An LPC typically contains a large number of points with high-precision coordinates and reflectance values, resulting in a large and redundant data volume that requires compression to reduce storage and transmission costs.

\begin{figure}[!t]
\centering
  \includegraphics[width=8.5cm]{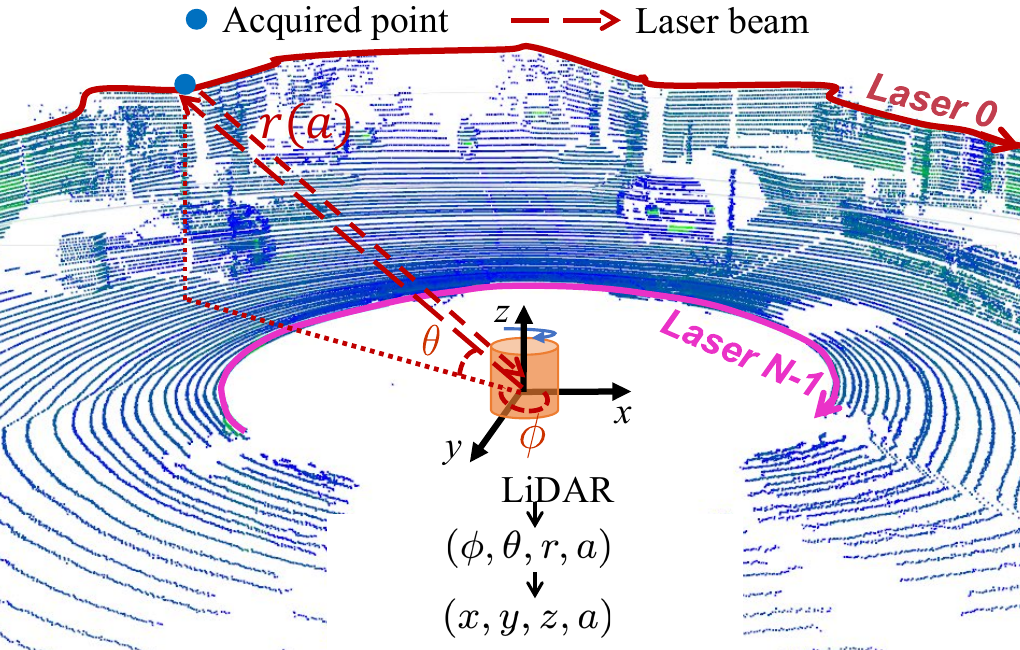} 
  \caption{Working principle of LiDAR. Multiple laser emitters with different
elevation angles $\theta$ scan the scene at successive azimuth angles $\phi$.
For each reflected laser pulse, the LiDAR measures the distance $r$ to the
object using time of flight and records the reflectance value $a$ from the
returned signal intensity. The spherical coordinates $(\phi,\theta,r)$ of each
point are then converted into Cartesian coordinates $(x,y,z)$ to form a LiDAR
point cloud.}
\label{fig1}
\vspace{-0.6cm} 
\end{figure}

To address this need, the Moving Picture Experts Group (MPEG) has standardized geometry-based point cloud compression (G-PCC) \cite{4}. In G-PCC, the geometry of LPCs is first compressed using octree geometry coding (OctGeom) \cite{5} or predictive geometry coding (PredGeom) \cite{6}. Reflectance attributes are then compressed based on the reconstructed geometry using the region-adaptive hierarchical transform (RAHT) \cite{7} or the predicting/lifting transform (PLT)  \cite{8}.

Despite its effectiveness, the G-PCC standard relies on handcrafted transforms and prediction modes, which makes it difficult to fully exploit the spatial and temporal dependencies within LPCs. Recently, deep learning-based methods \cite{9} have been proposed to further improve compression performance. For geometry compression, due to the inherent angular sampling mechanism of LiDAR, spherical coordinate-based methods achieve strong compression performance. Luo et al. \cite{10} improve compression by transforming LiDAR point clouds into the spherical coordinate system and construct an octree in that representation. Their method exploits the circular structure and azimuthal-angle invariance of rotating LiDAR point clouds, but it does not directly use the known angular resolution of the LiDAR sensor. Our previous works \cite{11}\cite{12} address this by embedding the angular-resolution prior into a predictive tree structure, achieving better compression performance. However, PredGeom and the methods in \cite{11}\cite{12} model correlations along the predictive tree only in the spatial domain and do not consider frequency-domain characteristics.

For learning-based reflectance compression, Wang et al. \cite{13} propose a multiscale framework that compresses reflectance through conditional probability prediction for lossless coding and progressive residual refinement for lossy coding. Hou et al. \cite{14} represent an LPC using a series of hierarchical layers and encode each point based on neighboring points in previously encoded layers. Although these methods achieve promising compression performance, they do not explicitly model the correlation between reflectance and surface properties.

To further improve compression performance, we propose PredSAC, a predictive tree-based framework for joint geometry and reflectance compression of LiDAR point clouds. The key novelty of PredSAC is that it extends predictive tree-based coding beyond spatial-domain analysis by introducing spectral-aware and surface-aware analysis. Specifically, we design two feature extraction modules. The first is a wavelet-based spectral feature extraction (WSFE) module, used for both geometry and reflectance compression, which analyzes the frequency-domain characteristics of encoded neighboring points using the discrete wavelet transform (DWT). The resulting wavelet coefficients are used to adaptively weight multiscale features, while the corresponding spatial offsets are used to generate positional embeddings. The second is a regional feature extraction (RFE) module for reflectance compression, which uses principal component analysis (PCA) on the reconstructed geometry to characterize local surface properties, including curvature, linearity, and planarity \cite{15}. By introducing these surface-aware features, RFE improves the modeling of reflectance probabilities. 

For geometry compression, we develop a rate-distortion (RD)-optimized predictive codec based on the WSFE module. The codec uses already coded and reconstructed points from either the current frame or a reference frame to predict the coordinates of the current point and to estimate the probability distribution of the prediction residuals for entropy coding. For reflectance compression, we design a context- and region-aware lossless codec that combines WSFE-based contextual features with RFE-based surface properties to estimate the probability distribution of reflectance more accurately. Experimental results on the \textit{SemanticKITTI} \cite{16} and \textit{Ford} \cite{17} datasets show that PredSAC outperforms the latest G-PCC test model TMC13 v31.0 \cite{18} and existing learning-based methods in both geometry and reflectance compression. The main contributions are summarized as follows.

\begin{enumerate}
\item {We propose PredSAC, a predictive tree-based framework for geometry and reflectance compression of LiDAR point clouds. Unlike existing predictive tree-based methods that rely only on spatial-domain analysis, PredSAC introduces spectral-aware and surface-aware feature modelling. It includes two feature extraction modules: a WSFE module and an RFE module. The WSFE module uses wavelet coefficients to adaptively aggregate multiscale convolutional features and is used for both geometry and reflectance compression. The RFE module uses PCA to characterize local surface properties and improve reflectance probability modelling.}

\item {For geometry compression, we develop an RD-optimized predictive codec based on the WSFE module. The codec predicts the coordinates of the current point and estimates the probability distribution of the corresponding prediction residuals, enabling more efficient entropy coding.}
\item {For reflectance compression, we design a context and region-aware codec. The codec combines WSFE-based contextual features with RFE-based surface properties to estimate the probability distribution of reflectance more accurately, which improves lossless reflectance compression.}
\end{enumerate}

The remainder of this paper is organized as follows. Section II reviews related work. Section III describes the proposed method in detail. Section IV presents and analyzes the experimental results. Finally, Section V concludes the paper and suggests directions for future work.

\vspace{-0.1cm}
\section{Related work}
This section reviews geometry compression methods first and then reflectance compression methods. For each category, we discuss traditional methods, including those in the G-PCC standard, followed by recent learning-based methods.

\vspace{-0.1cm} 
\subsection{Geometry Compression}
\textbf{Traditional methods.} 
The G-PCC standard \cite{4}\cite{19}, developed by MPEG, includes three main
geometry coding tools: triangle soup coding (Trisoup) \cite{20}, octree
geometry coding (OctGeom) \cite{5}, and predictive geometry coding (PredGeom) \cite{6}. Trisoup is mainly designed for dense point clouds with continuous surfaces and is threfore less suitable for sparse LPC compression. OctGeom represents the point cloud with an octree structure and entropy encodes the occupancy information of octree nodes using occupancy binary arithmetic coding (OBUF)  \cite{21}. PredGeom converts LPCs into the spherical coordinate system and sorts points according to their laser IDs and azimuth angles to construct predictive trees in angular mode \cite{22}. It then predicts the spherical coordinates of each point from previously reconstructed points and entropy encodes the prediction residuals. By exploiting the angular sampling structure of LiDAR sensors, PredGeom has been shown to achieve better RD performance than OctGeom and several learning-based methods for LiDAR point cloud compression \cite{11}\cite{23}. However, PredGeom relies on simple linear prediction models between neighboring points in the predictive tree or reference frames, which limits its ability to capture spatial and temporal dependencies. In addition, PredGeom quantizes the point cloud before prediction and removes duplicate points, which reduces the number of reconstructed points. This can degrade performance in downstream perception tasks.

In addition to G-PCC, several other geometry compression methods have been proposed for LiDAR point clouds. Yu et al. \cite{24} observed that, after LPCs are converted into the spherical coordinate system, the point distribution can deviate from the theoretically expected regular pattern. To address this issue, they proposed a trigonometric-function-based prediction model to regularize the distribution and improve compression efficiency. Tzamarias et al. \cite{25} proposed a real-time lossless geometry compression method based on run-length encoding for voxelized point clouds. Li et al. \cite{26} proposed a super-resolution framework guided by hierarchical priors, where content-adaptive prior information is encoded and used to improve the reconstruction performance of G-PCC.

\textbf{Learning-based methods.} Recently, deep learning-based methods have been widely studied to improve LPC compression performance. These methods can be broadly divided into two groups: autoencoder-based methods and autoregressive entropy-model-based methods.

Autoencoder-based methods form a common framework for point cloud geometry compression. Huang et al. \cite{27} used an encoder to extract latent representations of point clouds, which are entropy coded and then used by the decoder for reconstruction. Quach et al. \cite{28} introduced an RD loss function to jointly optimize bitrate and distortion. Later works \cite{29,30,31,32} further improved compression performance by using entropy models to estimate the probability distributions of latent representations. Wu et al. \cite{33} proposed a method that extracts geometric priors and structural deviations from human point clouds and uses them at the decoder to improve RD performance. For inter-frame coding, Akhtar et al. \cite{34} proposed a motion-compensation network that predicts the latent representation of the current frame from the previous frame. Although autoencoder-based methods are effective for dense point clouds, they are generally less suitable for LPCs because LPCs are sparse and have irregular sampling patterns.

Autoregressive entropy models first represent point clouds as voxels or octrees and then use entropy models to estimate occupancy probabilities. In voxel-based methods, each voxel occupancy is represented as a binary state, where 0 denotes empty and 1 denotes occupied. In octree-based methods, each occupied octree node is split into eight child nodes, and the occupancy pattern of these children is modelled as one of 255 non-empty possibilities for entropy coding.

For voxel-based methods, Nguyen et al. proposed CNet \cite{35}, which predicts the occupancy probability of a target voxel by conditioning on previously encoded voxels in a predefined scan order. However, its strictly sequential voxel-wise decoding process leads to high complexity. To reduce decoding time, they later proposed a multiscale variant, MS-VoxelDNN \cite{36}, which represents point clouds at multiple hierarchical resolutions and estimates occupancy probabilities at the current level using information from encoded coarser levels. Fan et al. \cite{37} designed a hierarchical entropy model that uses latent variables as context and applies a residual coding strategy with soft addition to improve compression performance. Wang et al. \cite{38} proposed SparsePCGC, a sparse tensor-based method that supports flexible selection of both inter-scale and intra-scale context. Building on SparsePCGC, Wang et al. \cite{39} proposed Unicorn by introducing inter-frame context and extending the framework to attribute compression. You et al. \cite{40} proposed RENO, which represents LPCs as one-shot sparse occupancy codes using multiscale sparse tensors, enabling real-time compression.

For octree-based methods, Huang et al. \cite{41} predicted the probability distribution of node occupancy using a multilayer perceptron (MLP)-based entropy model. Fu et al. \cite{42} proposed OctAttention, which uses an attention-based network to estimate occupancy probabilities. However, node-by-node decoding leads to high complexity. To address this issue, EHEM \cite{43} divides the nodes at each octree level into two groups: one group depends only on ancestor nodes, while the other depends on both ancestor nodes and the first group. In our previous work \cite{44}\cite{45}, we observed that entropy models should consider not only the positions of occupied subnodes but also their number. We therefore predicted the number of occupied subnodes to improve occupancy probability estimation. Wang et al. \cite{46} enhanced spatial and channel-wise context modelling through global-local perception and fine-grained feature interactions across channel dimensions. Biswas et al. \cite{47} proposed an inter-frame entropy model that uses encoded reference frames to predict the occupancy probabilities of nodes in the current frame. However, adjacent frames may be misaligned in the world coordinate system, which can reduce prediction accuracy. To address this problem, Luo et al. [48] proposed a misalignment-aware compression framework that handles both macroscopic and microscopic misalignments. For spherical-coordinate-based methods, Luo et al. \cite{10} converted LPCs into the spherical coordinate system and used octree-based entropy models, such as OctAttention and EHEM, for compression. This representation improved RD performance over Cartesian-coordinate octree coding baselines. Similarly, Cui et al. \cite{49} proposed a graph-driven entropy model to improve occupancy probability estimation. However, these methods \cite{10}\cite{49} do not explicitly use the angular resolution of LiDAR sensors.

Inspired by PredGeom, we proposed LPCM \cite{11} and Inter-LPCM \cite{12}, which use a long short-term memory (LSTM) network \cite{50} to capture spatial correlations among neighboring points along the predictive tree for accurate coordinate prediction. However, these methods optimize the prediction model using only the MSE loss, which is not equivalent to minimizing the bitrate of the prediction residuals. Moreover, they model correlations only in the spatial domain and do not consider frequency-domain information.

  \vspace{-0.2cm} 
\subsection{Reflectance Compression}
\textbf{Traditional methods.} 
The G-PCC standard includes two main attribute coding tools used for reflectance compression: RAHT and PLT. RAHT \cite{7}\cite{51} applies a hierarchical transform of reflectance attributes along the octree structure using a weighted Haar-like transform. PLT \cite{8}\cite{52} organizes point clouds into multiple levels of detail (LoDs), where points are processed in a coarse-to-fine order. At each level, reflectance is predicted from previously reconstructed neighboring points in coarser levels. In addition, Beemelmanns et al. \cite{53} proposed a projection-based compression method in which LPCs are projected onto images and then compressed using PNG \cite{54}.

\textbf{Learning-based methods.} Mao et al. \cite{55} proposed an end-to-end learning-based attribute compression framework that combines sampling, geometry-assisted multiscale feature extraction, and a global hyperprior model. However, this method is less suitable for sparse LPCs. Unicorn \cite{13} voxelizes the point cloud and uses low-scale priors from the current frame together with temporal reference frames. In lossless mode, it improves probability estimation of attribute intensities through conditional residual prediction. In lossy mode, it improves attribute reconstruction through progressive residual refinement. However, Unicorn is designed for general-purpose color attribute compression and is not optimized for reflectance compression. For reflectance-specific compression, Hou et al. \cite{14} proposed a method that organizes LPCs into multiple levels and predicts the probability distribution of reflectance in the current layer using neighboring points from previously reconstructed layers. Zhu et al. \cite{56} proposed SerLiC, which converts LPCs into a one-dimensional sequence according to the LiDAR scanning order. Under this ordering, the probability distribution of the current reflectance value is predicted from previously reconstructed reflectance values. SerLiC also considers the negative correlation between reflectance and the distance from the object to the LiDAR sensor.

Although G-PCC and the aforementioned learning-based methods have achieved promising reflectance compression performance, they do not explicitly model the dependency between reflectance and local surface properties. Reflectance is correlated not only with previously encoded reflectance values, but also with geometric factors such as measurement range, laser direction, and surface structure. These properties can be inferred from the reconstructed geometry. This motivates our region-aware reflectance codec, which uses PCA-based surface parameters to improve reflectance probability modelling.

\begin{figure*}[!t]\centering
  \includegraphics[width=18cm]{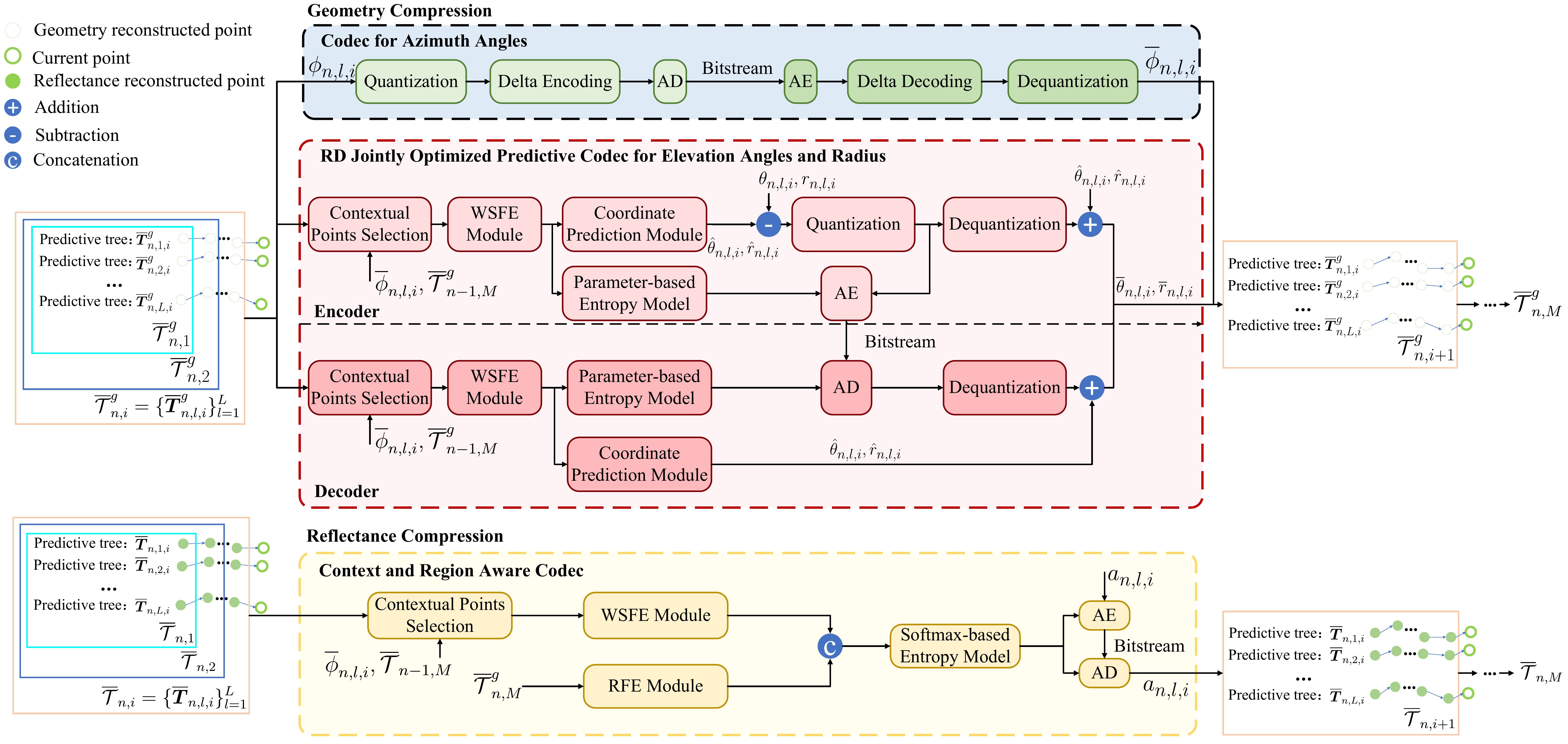}
  \vspace{-0.2cm} 
  \caption{Overall architecture of the proposed PredSAC. The predictive trees are processed in parallel. For geometry compression, the azimuth angle $\phi_{n,l,i}$ of the current point $\boldsymbol{p}_{n,l,i}$ is first quantized into an integer value $h_{n,l,i}$, which is encoded using delta coding followed by entropy coding. The radius $r_{n,l,i}$ and elevation angle $\theta_{n,l,i}$ are then encoded using contextual points selected according to the reconstructed azimuth angle $\overline{\phi}_{n,l,i}$. These contextual points are selected from the currently reconstructed predictive-tree set $\overline{\mathcal{T}}^{g}_{n,i}$ and, in inter-frame mode, from the reconstructed predictive-tree set $\overline{\mathcal{T}}^{g}_{n-1,M}$ of the reference frame $\overline{\boldsymbol{P}}_{n-1}$. The selected contextual points are fed into the proposed WSFE module to extract frequency-domain contextual features. These features are used by the coordinate prediction module to predict the current radius and elevation angle, and by the parameter-based entropy model to estimate the probability distributions of the corresponding quantized residuals. The decoded residuals are dequantized and added to the predicted values to obtain the reconstructed radius $\overline{r}_{n,l,i}$ and elevation angle $\overline{\theta}_{n,l,i}$. The reconstructed point $\overline{\boldsymbol{p}}_{n,l,i}$ is then used to update $\overline{\mathcal{T}}^{g}_{n,i}$ to $\overline{\mathcal{T}}^{g}_{n,i+1}$ for encoding the next point. Repeating this process yields the reconstructed geometry $\overline{\mathcal{T}}^{g}_{n,M}$. For reflectance compression, the WSFE module extracts contextual features from $\overline{\mathcal{T}}_{n,i}$, which contains the reconstructed geometry and previously encoded reflectance values. The proposed RFE module extracts surface properties from $\overline{\mathcal{T}}^{g}_{n,M}$. The WSFE-based contextual features and RFE-based surface properties are concatenated and fed into a softmax-based entropy model to estimate the probability distribution of the reflectance value $a_{n,l,i}$ for lossless entropy coding. This point-wise process is repeated until the reflectance of the entire point cloud is compressed.}
  \label{fig2}
\vspace{-0.4cm} 
\end{figure*}

\section{Proposed Method}
The architecture of the proposed PredSAC is shown in Fig. 2. Under the predictive tree structure, geometry is compressed first, and reflectance is then compressed based on the reconstructed geometry. For geometry compression, we first quantize the azimuth angles using the azimuth angular resolution of the LiDAR sensor. The quantized azimuth values are then encoded using delta coding followed by entropy coding. The elevation angles and radii are encoded point by point, following the order of points in the predictive tree, using the proposed RD-optimized predictive codec. For each current point, contextual points are selected from already reconstructed neighboring points in either intra-frame or inter-frame mode, depending on the similarity between the current frame and the reconstructed reference frame. The proposed WFSE module then extracts contextual features by analysing frequency-domain characteristics of the selected points. These features are used by the coordinate prediction module to predict the elevation angle and radius of the current point. They are also used by a parameter-based entropy model to estimate the probability distribution of the corresponding prediction residuals, which are then entropy coded. For reflectance compression, we design a context- and region-aware codec to estimate the probability distribution of each reflectance value. The WSFE module extracts contextual features from already encoded neighboring points, while the RFE module derives local surface properties from the reconstructed geometry. These two types of features are concatenated and fed into a softmax-based entropy model, whose output distribution is used for entropy coding of the reflectance values.

\subsection{Predictive tree construction} 
The LPC $\boldsymbol{P}_n$ is represented as a set of predictive trees, denoted by $\mathcal{T}_{n,M} = \{\boldsymbol{T}_{n,l,M}\}_{l=1}^{L}$, using the method proposed in our previous work \cite{11}. Here, $\boldsymbol{T}_{n,l,M}$ denotes the predictive tree associated with laser ID $l$ in point cloud $\boldsymbol{P}_n$. The indices $n$, $l$, and $i$ denote the point cloud, predictive tree, and point indices, respectively, while $L$ and $M$ denote the number of predictive trees and the maximum number of points in a predictive tree. Specifically, the geometry of each point in $\boldsymbol{P}_n$ is transformed into the spherical coordinate system, where a point is denoted as $\boldsymbol{p}_{n,l,i} = (r_{n,l,i}, \theta_{n,l,i}, \phi_{n,l,i}, l, a_{n,l,i})$. Here, $r_{n,l,i}$, $\theta_{n,l,i}$, and $\phi_{n,l,i}$ are the radial distance, elevation angle, and azimuth angle, respectively, and $a_{n,l,i}$ is the reflectance value. The laser ID $l$ can be inferred from the reconstructed points and does not need to be explicitly encoded. Points with the same laser ID are sorted in ascending order of azimuth angle to form one predictive tree. Since different predictive trees may contain different numbers of points, zero-padding is applied so that all trees have the same length $M$. The padding length of each tree is encoded so that padded points can be excluded from residual coding and do not introduce unnecessary bitrate overhead. The resulting set of predictive trees is denoted by $\mathcal{T}_{n,M}$. During encoding, the predictive trees in $\mathcal{T}_{n,M}$ are processed in parallel. Within each $\boldsymbol{T}_{n,l,M}$, points are encoded sequentially. The current point is encoded using only previously encoded and reconstructed points. At step $i$, these reconstructed points form the dynamic reconstructed tree state $\overline{\boldsymbol{T}}_{n,l,i}$, which contains the reconstructed points $\overline{\boldsymbol{p}}_{n,l,1}, \ldots, \overline{\boldsymbol{p}}_{n,l,i-1}$. The corresponding set of dynamically
reconstructed predictive trees is denoted by $\overline{\mathcal{T}}_{n,i}$. For geometry compression, the azimuth angle $\phi$ is encoded first, followed by the radial distance $r$ and the elevation angle $\theta$. The reflectance is then compressed based on the reconstructed geometry.

\subsection{Azimuth Angles Compression} 
Due to the sampling mechanism of LiDAR, the differences in azimuth angles between adjacent points in the acquisition order (i.e., the order of points in the predictive tree) are approximately integer multiples of the LiDAR’s azimuth angular resolution $\phi_{\mathrm{ar}}$. Therefore, we quantize the azimuth angle $\phi_{n,l,i}$ of the current point $\boldsymbol{p}_{n,l,i}$ into an integer representation $h_{n,l,i}$ using a unit angle $\phi_{\mathrm{unit}}$ derived
from $\phi_{\mathrm{ar}}$:
\begin{equation}
h_{n,l,i} = \left\lfloor \frac{\phi_{n,l,i}}{\phi_{\mathrm{unit}}} \right\rceil,
\end{equation}
where $\phi_{\mathrm{unit}} = \frac{\phi_{\mathrm{ar}}}{q_{\phi}}$, $q_{\phi}$ is an integer that controls the quantization granularity, and $\left\lfloor \cdot \right\rceil$ denotes rounding to the nearest integer. The quantized azimuth value is then delta coded by computing the difference between the quantized azimuth value of the current point and the previously reconstructed quantized azimuth value
\begin{equation}
\Delta h_{n,l,i} = h_{n,l,i} - \overline{h}_{n,l,i-1}.
\end{equation}
where $\overline{h}_{n,l,i-1}$ is the previously reconstructed quantized azimuth value. Finally,  $\Delta h_{n,l,i}$ is entropy encoded using a context-adaptive binary arithmetic coder (CABAC) \cite{57}.

\begin{figure}[!t]
\centering
  \includegraphics[width=9cm]{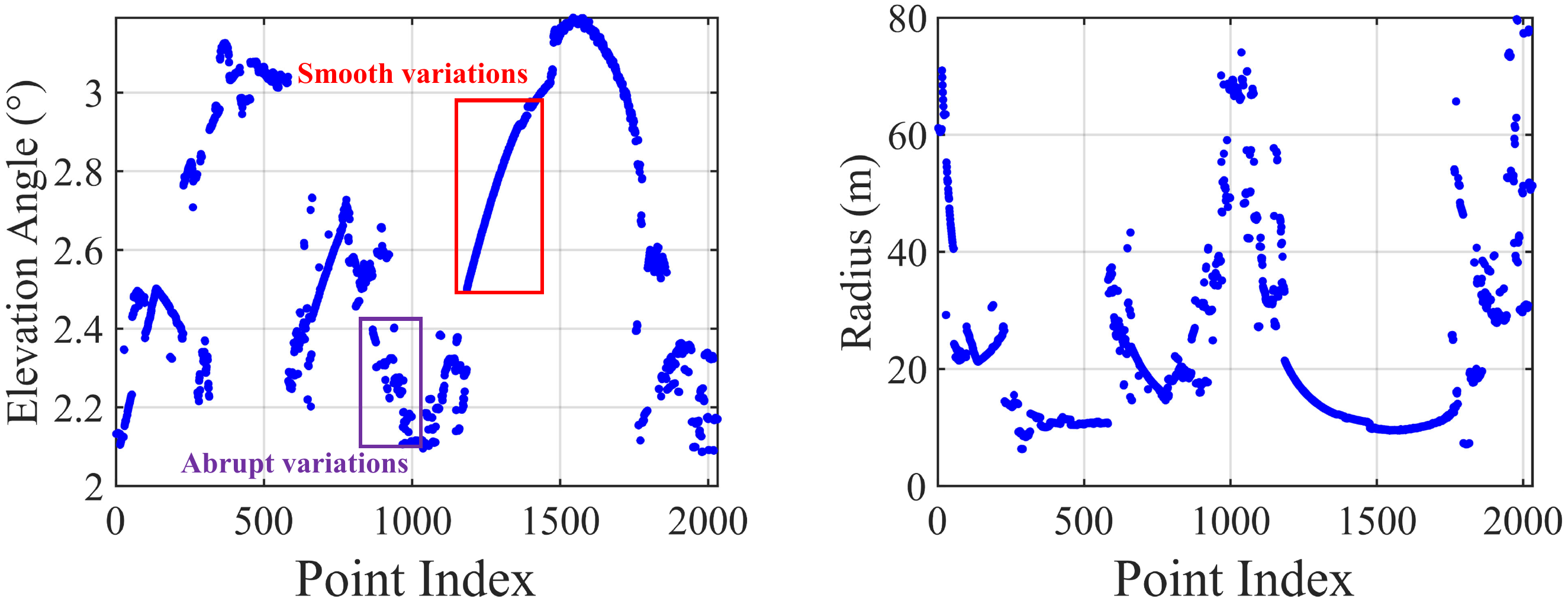}
  \vspace{-0.4cm}
  \caption{Variances of the elevation angle and radius in a predictive tree}
  \label{fig3}
  \vspace{-0.3cm}
\end{figure}

At the decoder, $\Delta h_{n,l,i}$ is first entropy decoded. The quantized azimuth value is then reconstructed as
\begin{equation}
\overline{h}_{n,l,i} = \overline{h}_{n,l,i-1} + \Delta h_{n,l,i},
\end{equation}
Since delta coding and entropy coding are lossless, $\overline{h}_{n,l,i}=h_{n,l,i}$. The reconstructed azimuth angle $\overline{\phi}_{n,l,i}$ is then obtained as
\begin{equation}
\overline{\phi}_{n,l,i} = \phi_{\mathrm{unit}} \times \overline{h}_{n,l,i}.
\end{equation}

\subsection{Elevation Angles and Radius Compression} 
The radius and elevation angle are jointly compressed. In \cite{11}, we observed a negative correlation between these two components along the predictive tree (Fig. 3). This correlation can be exploited for more effective joint modeling of the radius and the elevation angle \cite{58}. Motivated by this observation, as shown in Fig. 4, we model these two components jointly to improve the accuracy of coordinate prediction. 

\begin{figure*}[!t]\centering
  \includegraphics[width=18cm]{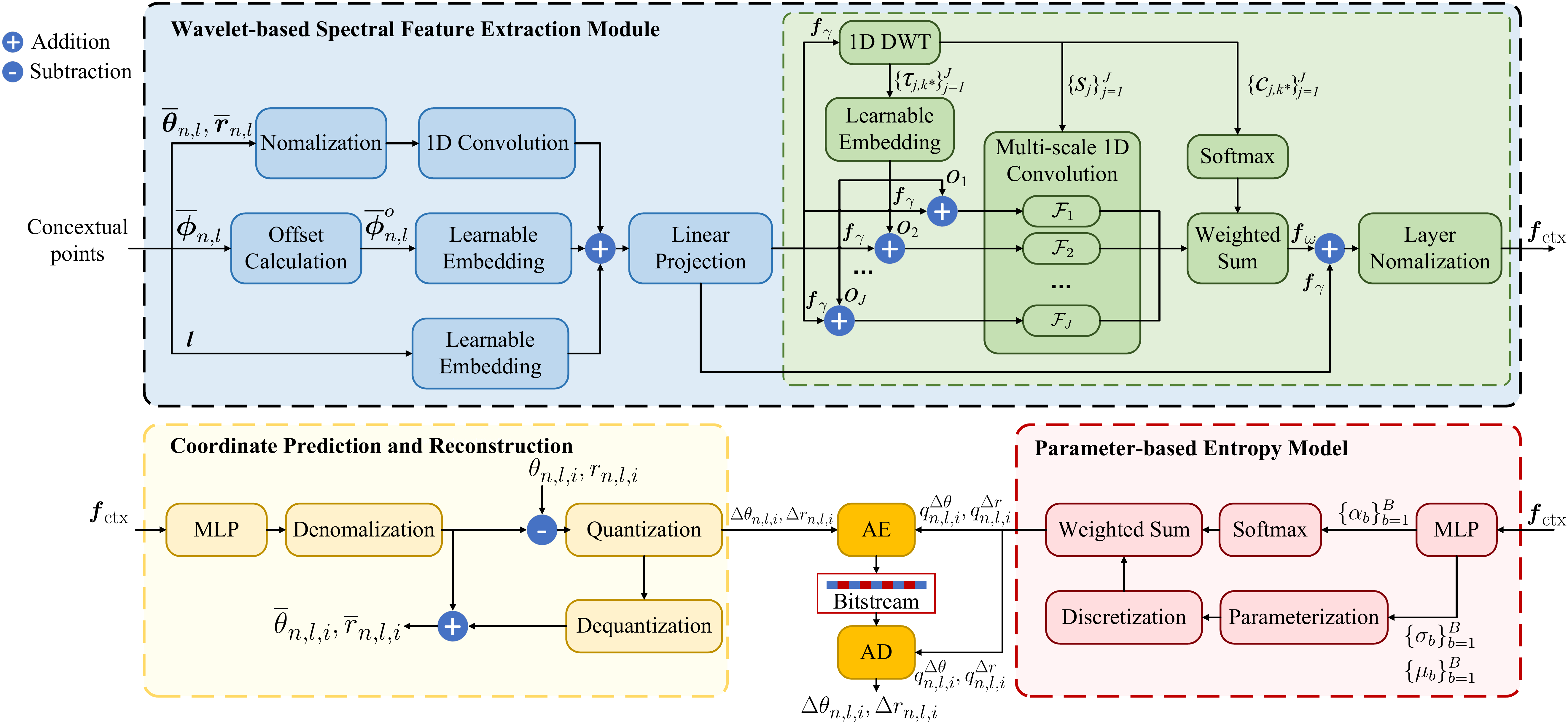}
  \vspace{-0.2cm} 
  \caption{Compression pipeline for radius and elevation angle. The selected contextual points are first separated into four components: $\overline{\boldsymbol{\theta}}_{n,l}$, $\overline{\boldsymbol{r}}_{n,l}$, $\overline{\boldsymbol{\phi}}_{n,l}$, and $\boldsymbol{l}$. The components $\overline{\boldsymbol{\theta}}_{n,l}$ and $\overline{\boldsymbol{r}}_{n,l}$ are normalized and processed by a 1D convolution layer. The relative azimuth offset $\overline{\boldsymbol{\phi}}^{o}_{n,l}$ and the laser-ID vector $\boldsymbol{l}$ are passed through learnable embedding layers to capture positional and categorical information, respectively. These features are fused and fed into a linear projection layer to obtain $\boldsymbol{f}_{\gamma}$. A 1D DWT is then applied to analyze $\boldsymbol{f}_{\gamma}$. At each decomposition scale $j$, the coefficient with the largest absolute value, $c_{j,k^*}$, is selected together with its spatial offset $\tau_{j,k^*}$ and scale $s_j$. The scale $s_j$ determines the kernel size of the corresponding multiscale 1D convolution layer $\mathcal{F}_j(\cdot)$, while $\tau_{j,k^*}$ is used to generate a positional embedding. The selected coefficients $\{c_{j,k^*}\}_{j=1}^{J}$ are normalized by a softmax layer and used as weights to aggregate the multiscale features into the wavelet feature $\boldsymbol{f}_w$. The wavelet feature $\boldsymbol{f}_w$ is then fused with $\boldsymbol{f}_{\gamma}$ through a residual connection and processed by layer normalization to obtain the contextual feature $\boldsymbol{f}_{\mathrm{ctx}}$. For coordinate prediction and reconstruction, $\boldsymbol{f}_{\mathrm{ctx}}$ is fed into a three-layer MLP followed by denormalization to predict the radius and elevation angle, $\hat{r}_{n,l,i}$ and $\hat{\theta}_{n,l,i}$. The prediction residuals are quantized to obtain $\Delta r_{n,l,i}$ and $\Delta\theta_{n,l,i}$, which are then dequantized and added to the predicted values to obtain the reconstructed coordinates $\overline{r}_{n,l,i}$ and $\overline{\theta}_{n,l,i}$. In parallel, the parameter-based entropy model feeds $\boldsymbol{f}_{\mathrm{ctx}}$ into another three-layer MLP to predict the parameters $\boldsymbol{\sigma}=\{\sigma_b\}_{b=1}^{B}$, $\boldsymbol{\mu}=\{\mu_b\}_{b=1}^{B}$, and $\boldsymbol{\alpha}=\{\alpha_b\}_{b=1}^{B}$ of a $B$-component GMM. The GMM is used to construct the probability distributions ${q}^{\Delta r}_{n,l,i}$ and ${q}^{\Delta\theta}_{n,l,i}$, which are used to entropy code the corresponding quantized residuals.}
  \label{fig4}
\vspace{-0.3cm} 
\end{figure*}

\textbf{Contextual points selection.} We construct contextual points for the current point $\boldsymbol{p}_{n,l,i}$ from $\overline{\mathcal{T}}_{n,i}^g$ and $\overline{\mathcal{T}}_{n-1,M}^g$, where the superscript $g$ indicates that only reconstructed point coordinates are used. The former contains the reconstructed points available in the current frame $\boldsymbol{P}_{n}$ at coding step $i$, while the latter contains the reconstructed points of the reference frame $\overline{\boldsymbol{P}}_{n-1}$. We compute the PSNR  between $\boldsymbol{P}_n$ and $\overline{\boldsymbol{P}}_{n-1}$ \cite{59} to choose the prediction mode. If the PSNR exceeds a predefined threshold, inter-frame mode is activated; otherwise, intra-frame mode is used. The selected mode is encoded in the bitstream for decoding.

In inter-frame mode, contextual points are selected from the reconstructed predictive tree $\overline{\boldsymbol{T}}_{n,l,i}^g\in\overline{\mathcal{T}}_{n,i}^g$ and $\overline{\boldsymbol{T}}_{n-1,l,M}^g\in\overline{\mathcal{T}}_{n-1,M}^g$. From $\overline{\boldsymbol{T}}_{n,l,i}^g$, the reconstructed points $\{\overline{\boldsymbol{p}}_{n,l,v}\}_{v=i-\xi}^{i-1}$ are selected as intra-frame neighboring points. From $\overline{\boldsymbol{T}}_{n-1,l,M}^g$, we locate the point $\overline{\boldsymbol{p}}_{n-1,l,u}$ whose azimuth angle is closest to $\overline{\phi}_{n,l,i}$, and select the points $\{\overline{\boldsymbol{p}}_{n-1,l,v}\}_{v=u}^{u+\xi-1}$ as inter-frame neighboring points. If fewer than $\xi$ intra-frame neighboring points are available, additional inter-frame points are included for completion. Conversely, if fewer than $\xi$ inter-frame neighboring points are available, additional intra-frame neighboring points are used. The selected intra-frame and inter-frame neighboring points are then concatenated and reordered according to their azimuth angles to maintain the spatial continuity of the sequence. In intra-frame mode, no reference-frame points are used; instead, the contextual point set consists of the previous $2\xi$ reconstructed points,
$\{\overline{\boldsymbol{p}}_{n,l,v}\}_{v=i-2\xi}^{i-1}$. If fewer than $2\xi$ neighboring points are available, zero-padding is applied to obtain a fixed-size input.

\textbf{WSFE module.} As illustrated in Fig. 3, point coordinates usually vary smoothly along a predictive tree, but they can change abruptly near object boundaries. These abrupt changes make coordinate prediction challenging.  

To address this issue, we propose the WSFE module shown in Fig. 4. WSFE uses the DWT \cite{60} to capture frequency-domain characteristics of the contextual points while preserving the spatial locations of abrupt coordinate variations. Specifically, the contextual points are decomposed into three reconstructed coordinate components $\overline{\boldsymbol{\theta}}_{n,l}$, $\overline{\boldsymbol{r}}_{n,l}$, $\overline{\boldsymbol{\phi}}_{n,l}$ and one laser-ID component $\boldsymbol{l}$. Here, each coordinate component consists of the corresponding coordinate values of the contextual points. For instance, $\overline{\boldsymbol{\theta}}_{n,l} = \{\overline{{\theta}}_{n,l,v}\}_{v=i-2\xi}^{i-1}$ in the intra-frame mode, or $\overline{\boldsymbol{\theta}}_{n,l} = \bigl\{\overline{\theta}_{n-1,l,v}\bigr\}_{v=u}^{u+\xi-1}
\;\cup\;
\bigl\{\overline{{\theta}}_{n,l,v}\bigr\}_{v=i-\xi}^{i-1}$ in the inter-frame mode. The same construction is applied to $\overline{\boldsymbol{r}}_{n,l}$ and $\overline{\boldsymbol{\phi}}_{n,l}$. The vector $\boldsymbol{l}$ consists of the laser IDs of the contextual points. Since all contextual points share the same laser ID, we repeat this ID to form the vector $\boldsymbol{l} \in \mathbb{Z}^{2 \xi}$ for subsequent processing. 
Due to their different distributions, $\overline{\boldsymbol{\theta}}_{n,l}$ and $\overline{\boldsymbol{r}}_{n,l}$ are first normalized and then processed by a 1D convolution layer to capture local dependencies among the contextual points. The azimuth component $\overline{\boldsymbol{\phi}}_{n,l}$ is further represented as a relative offset with respect to $\overline{\phi}_{n,l,i}$, which can be expressed as
\begin{equation}
\overline{\boldsymbol{\phi}}_{n,l}^{\,o}
=
\frac{
\overline{\boldsymbol{\phi}}_{n,l}
-
\overline{\phi}_{n,l,i}\boldsymbol{e}
}{
\phi_{\mathrm{ar}}
},
\end{equation}
where $\boldsymbol{e}$ denotes an all-one vector with the same dimension as $\overline{\boldsymbol{\phi}}_{n,l}$. The relative offset $\overline{\boldsymbol{\phi}}_{n,l}^o$ and $\boldsymbol{l}$ are processed by learnable embedding layers to capture positional and categorical information, respectively. The output of the 1D convolution layer is added to the output of the embedding layers, and then fed into a linear projection layer to obtain the feature representation $\boldsymbol{f}_{\gamma} \in \mathbb{R}^{D \times 2 \xi \times 64}$ where $D$ denotes the batch size, $2\xi$ is the sequence length, and 64 is the channel dimension. This can be expressed as
\begin{equation}
\boldsymbol{f}_{\gamma} = \mathcal{F}_{\mathrm{lin}}\Big(
\mathcal{F}_{\mathrm{conv}}(\overline{\boldsymbol{\theta}}_{n,l}, \overline{\boldsymbol{r}}_{n,l})+
\mathcal{E}_{\phi}(\overline{\boldsymbol{\phi}}_{n,l}^o)\oplus
\mathcal{E}_{\mathrm{id}}({\boldsymbol{l}})
\Big),
\end{equation}
where $\mathcal{F}_{\mathrm{conv}}(\cdot)$ denotes the 1D convolution layer, $\mathcal{E}_{\phi}(\cdot)$ and $\mathcal{E}_{\mathrm{id}}(\cdot)$ denote
learnable embedding layers,  $\mathcal{F}_{\mathrm{lin}}(\cdot)$ denotes the
linear projection layer, and $\oplus$ denotes concatenation. 

As shown in the green box of Fig. 4, we extract the dominant wavelet components of $\boldsymbol{f}_{\gamma}$ by selecting the coefficient with the maximum absolute value at each decomposition scale, along with its corresponding offset and scale. Specifically, we apply a 1D DWT along the sequence length dimension of $\boldsymbol{f}_{\gamma}$. At each decomposition scale $s_j = 2^j$, the input signal is convolved with a pair of low-pass and high-pass filters, followed downsampling by a factor of 2. The low-frequency coefficients are recursively decomposed at the next scale, while the high-frequency coefficients are retained. The set of high-frequency coefficients $\boldsymbol{c}_j = \{c_{j,k}\}_{k=1}^K$ is computed using wavelet basis functions with spatial offsets $\boldsymbol{\tau}_j = \{\tau_{j,k}=2^j\times k\}_{k=1}^K$, where $K=\left\lfloor \frac{2\xi}{2^j} \right\rfloor$. Each coefficient $c_{j,k}$ corresponds to the response of $\boldsymbol{f}_{\gamma}$ to a wavelet basis function with offset $\tau_{j,k}$ and scale $s_j$. Across all decomposition scales, the 1D DWT can be expressed as
\begin{equation}
\{ \boldsymbol{c}_j \}_{j=1}^{J} = \mathcal{W}_{1D}(\boldsymbol{f}_{\gamma};\{\boldsymbol{\tau}_j\}_{j=1}^{J}, \{ s_j \}_{j=1}^{J}),
\end{equation}
where $\mathcal{W}_{1D}(\cdot)$ denotes the 1D DWT, and $J$ represents the maximum decomposition scale, which is set to $J=\left\lfloor \log_2 \xi \right\rfloor$ \cite{60}.

At each decomposition scale $s_j$, the coefficient with the maximum absolute value represents the strongest response to the original signal. Consequently, we select the maximum absolute coefficient $c_{j,k^*}$ from $\boldsymbol{c}_j$, together with its corresponding offset $\tau_{j,k^*}$ to formulate the wavelet feature $\boldsymbol{w}_j = (c_{j,k^*}, \tau_{j,k^*}, s_j)$, where $k^*$ denotes the index of the maximum absolute coefficient. Here, $c_{j,k^*}$ represents the response to the original signal, while $\tau_{j,k^*}$ represents the offset of the corresponding wavelet, indicating the spatial location where abrupt variations are likely to occur. 

For each $\boldsymbol{w}_j$, $s_j$ determines the kernel size of the corresponding 1D convolution layer $\mathcal{F}_{j}(\cdot)$, $\tau_{j,k^*}$ is used to generate positional embeddings, and $c_{j,k^*}$ serves as a weight to fuse features across different scales. Specifically, $\tau_{j,k^*}$ is fed into a learnable embedding layer $\mathcal{E}_{\tau}(\cdot)$ to capture the spatial location of potential coordinate variations. This embedding is then fused with $\boldsymbol{f}_{\gamma}$ via element-wise addition and passed through $\mathcal{F}_{j}(\cdot)$, producing the feature $\boldsymbol{f}_j$. Since there are $J$ wavelet features, a multiscale feature set $\{\boldsymbol{f}_j\}_{j=1}^J$ is generated. Subsequently, the coefficients set $\{c_{j,k^*}\}_{j=1}^J$ are passed through a softmax layer to compute normalized weights, which are then used to aggregate $\{\boldsymbol{f}_j\}_{j=1}^J$ into the final representation $\boldsymbol{f}_w$:
\begin{equation}
\boldsymbol{f}_w = \sum_{j=1}^{J} \big(\underbrace{ \frac{\exp(c_{j,k^*})}{\sum_{m=1}^{J} \exp(c_{m,k^*})} }_{\mathrm{Weight}} \times \underbrace{\mathcal{F}_{j} ( \boldsymbol{f}_{\gamma} + \mathcal{E}_{\tau}(\tau_{j,k^*})) \big)}_{\mathrm{Scale-specific feature}}.
\end{equation}
To preserve the original spatial information and enhance training stability, the aggregated wavelet feature $\boldsymbol{f}_w$ is fused with the spatial feature $\boldsymbol{f}_{\gamma}$ via a residual connection. The resulting representation is processed by Layer Normalization (LN) to yield the contextual feature $\boldsymbol{f}_{\mathrm{ctx}}$, which is subsequently used for coordinate prediction and probability estimation.

\textbf{Coordinate prediction.} The coordinate prediction module predicts the radius and elevation angle, which are then used to compute prediction residuals. The contextual feature $\boldsymbol{f}_{\mathrm{ctx}}$ is fed into a three-layer MLP to obtain the predicted radius $\hat{r}_{n,l,i}$ and predicted elevation angle $\hat{\theta}_{n,l,i}$ of the current point $\boldsymbol{p}_{n,l,i}$. Taking the radius as an example, the quantized residual is computed as
\begin{equation}
\Delta r_{n,l,i}
=
\left\lfloor
\frac{r_{n,l,i}-\hat{r}_{n,l,i}}{q_r}
\right\rceil,
\end{equation}
where $q_r$ is the quantization step for the radius. The reconstructed radius is then obtained by dequantization:
\begin{equation}
\overline{r}_{n,l,i}
=
\Delta r_{n,l,i}\times{q_r} + \hat{r}_{n,l,i}.
\end{equation}

The same procedure is applied to obtain the quantized residual $\Delta\theta_{n,l,i}$ and the reconstructed elevation angle
$\overline{\theta}_{n,l,i}$. The reconstructed point $\overline{\boldsymbol{p}}_{n,l,i}$ is then formed, and the reconstructed predictive-tree set $\overline{\mathcal{T}}_{n,i}^g$ is updated to $\overline{\mathcal{T}}^{g}_{n,i+1}$. The updated set provides contextual points for encoding the next point $\boldsymbol{p}_{n,l,i+1}$.

\textbf{Parameter-based entropy model.} Because the quantized residuals can take a wide range of values, we use a parameter-based entropy model to estimate the probability distributions of $\Delta r_{n,l,i}$ and $\Delta\theta_{n,l,i}$. Taking $\Delta{r}_{n,l,i}$ as an example, the contextual feature $\boldsymbol{f}_{\mathrm{ctx}}$ is processed by a three-layer MLP to predict the parameters
$\boldsymbol\sigma=\{\sigma_{b}\}_{b=1}^B$, $\boldsymbol\mu=\{\mu_{b}\}_{b=1}^B$, and $\boldsymbol\alpha=\{\alpha_{b}\}_{b=1}^B$ of a $B$-component Gaussian mixture
model (GMM). Here, $\mu_b$, $\sigma_b$, and $\alpha_b$ denote the mean, standard deviation, and coefficient of the $b$-th Gaussian component, respectively.
Specifically, $\mu_b$ and $\sigma_b$ parameterize the $b$-th Gaussian distribution:
\begin{equation}
\mathcal{N}_{b}(\Delta{r}_{n,l,i}; \mu_{b}, \sigma_{b}) = \frac{1}{\sigma_{b}\sqrt{2\pi}} \exp\left( -\frac{(\Delta{r}_{n,l,i} - \mu_{b})^2}{2\sigma_{b}^2} \right).
\end{equation}
To facilitate entropy coding, each Gaussian density $\mathcal{N}_b$ is discretized into a probability mass function (PMF) by integrating over the unit-width bin centered at the integer residual $\Delta r_{n,l,i}$:
\begin{equation}
q_b(\Delta r_{n,l,i})
=
\int_{\Delta r_{n,l,i}-\frac{1}{2}}^{\Delta r_{n,l,i}+\frac{1}{2}}
\mathcal{N}_b(t;\mu_b,\sigma_b)\,dt .
\end{equation}
The final PMF $q^{\Delta r}_{n,l,i}(\Delta r_{n,l,i})$ is computed as the
weighted sum of the component PMFs:
\begin{equation}
q^{\Delta r}_{n,l,i}(\Delta r_{n,l,i})
=
\sum_{b=1}^{B}
\omega_b \times q_b(\Delta r_{n,l,i}),
\end{equation}
where $\omega_b$ is obtained by applying a softmax function to the coefficients
$\{\alpha_b\}_{b=1}^{B}$. The probability $q^{\Delta r}_{n,l,i}(\Delta r_{n,l,i})$ is then used for entropy coding. The same procedure is applied to entropy coding of $\Delta\theta_{n,l,i}$.

\textbf{Decoding.} The decoding process mirrors the encoding pipeline and uses the same modules for contextual point selection, feature extraction, coordinate prediction, and probability estimation. Since all operations depend only on previously reconstructed points, encoder-decoder synchronization is maintained.

\textbf{Training.} We train the proposed network using a joint RD optimization framework. The distortion is measured by the MSE loss between the predicted and ground-truth coordinates in the radius and elevation-angle dimensions:
\begin{equation}
\mathcal{L}_{\mathrm{MSE}} = \frac{1}{2N} \sum_{i=1}^{N} \left[ (r_{n,l,i} - \hat{r}_{n,l,i})^2 + (\theta_{n,l,i} - \hat{\theta}_{n,l,i})^2 \right],
\end{equation}
where $N$ denotes the number of points in the sequence. 
The rate term is optimized using the negative log-likelihood (NLL) loss of the quantized residuals:
\begin{equation}
\mathcal{L}_{\mathrm{NLL}} = -\sum_{i=1}^{N} \left[\log{q_{n,l,i}^{\Delta{r}}(\Delta r_{n,l,i})} + \log{q_{n,l,i}^{\Delta{\theta}}(\Delta \theta_{n,l,i}}) \right],
\end{equation}
where $q^{\Delta r}_{n,l,i}(\Delta r_{n,l,i})$ and
$q^{\Delta \theta}_{n,l,i}(\Delta \theta_{n,l,i})$ are the predicted probabilities of $\Delta r_{n,l,i}$ and $\Delta\theta_{n,l,i}$, respectively. The final loss is a weighted sum of the distortion and rate terms:
\begin{equation}
\mathcal{L} = \mathcal{L}_{\mathrm{MSE}} + \lambda \times \mathcal{L}_{\mathrm{NLL}}.
\end{equation}
where $\lambda$ is set to 0.2 to balance distortion and bitrate.

\textbf{Remark:} Autoencoder-based methods \cite{29,30,31,32} typically require training multiple models with different values of $\lambda$ to achieve compression at different bitrates. In contrast, in our method, the RD trade-off is controlled by the quantization steps. This allows a single trained model to support multiple bitrates by adjusting the quantization steps.

\begin{figure*}[!t]\centering
  \includegraphics[width=18cm]{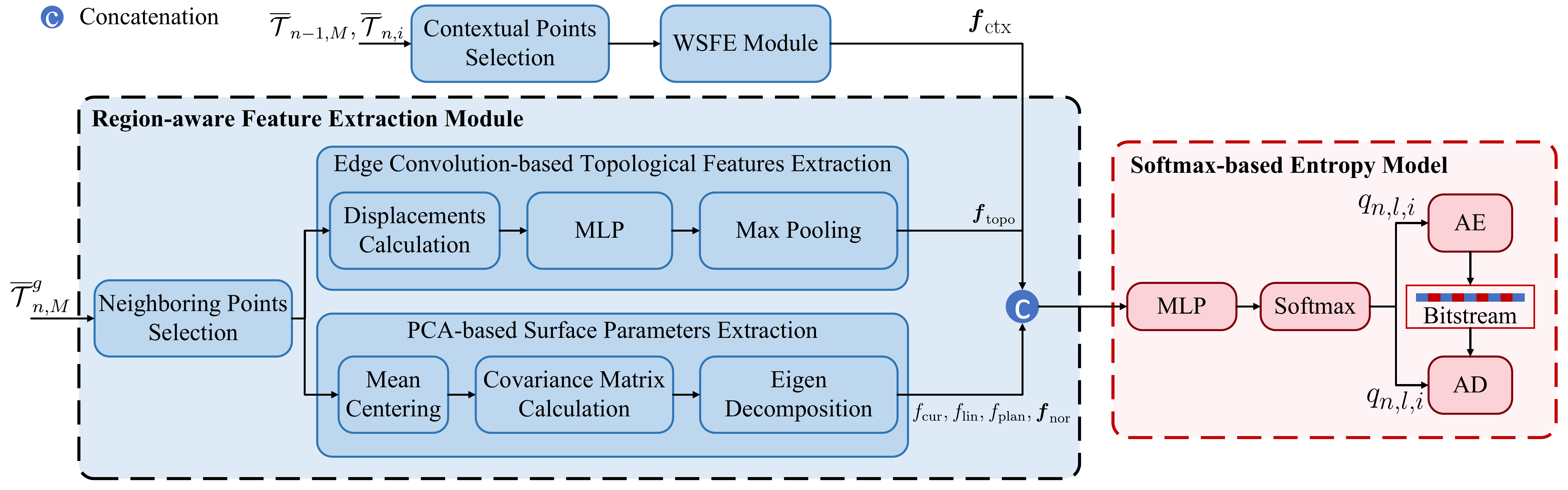}
  \vspace{-0.3cm}
  \caption{Overall architecture of the proposed context and region-aware reflectance codec. For contextual feature extraction, contextual points are selected from the reconstructed reference predictive-tree set $\overline{\mathcal{T}}_{n-1,M}$ and the currently reconstructed predictive-tree set $\overline{\mathcal{T}}_{n,i}$, which contains the reconstructed geometry and previously decoded reflectance values. The WSFE module processes these points to generate the contextual feature $\boldsymbol{f}_{\mathrm{ctx}}$. In parallel, surface-property extraction is done by selecting neighboring points from $\overline{\mathcal{T}}_{n,M}^g$, which contains the complete reconstructed geometry of the current point cloud. This process has two paths. One path applies PCA to derive explicit surface parameters, including curvature $f_{\mathrm{cur}}$, linearity $f_{\mathrm{lin}}$, planarity $f_{\mathrm{plan}}$, and surface normal $\boldsymbol{f}_{\mathrm{nor}}$. The other path uses edge convolution to capture the latent topological feature $\boldsymbol{f}_{\mathrm{topo}}$. The feature $\boldsymbol{f}_{\mathrm{topo}}$ is concatenated with the explicit surface parameters to form the surface-property feature $\boldsymbol{f}_{\mathrm{surf}}$. Finally, $\boldsymbol{f}_{\mathrm{ctx}}$ and $f_{\mathrm{surf}}$ are concatenated and processed by an MLP. The MLP output is passed through a softmax layer to produce the discrete probability distribution $q_{n,l,i}$, which is used to entropy code the reflectance value $a_{n,l,i}$. }
  \label{fig5}
\vspace{-0.5cm} 
\end{figure*}

\vspace{-0.2cm} 
\subsection{Reflectance Compression} 
Reflectance is encoded after geometry compression and follows the same predictive tree structure. The reflectance value of a point is derived from the intensity of the returned laser signal, which is affected by the measurement range, incidence angle, and intrinsic surface properties of the object. Therefore, we propose a lossless reflectance codec that uses both contextual information from encoded points and surface properties derived from the reconstructed geometry. As shown in Fig. 5, the WSFE module extracts contextual features, while the proposed RFE module captures local surface properties. These features are concatenated and fed into a softmax-based entropy model to estimate the probability distribution of the reflectance value, which is then used for entropy coding.

\textbf{Feature extraction.} The contextual feature extraction pipeline is similar to that used for geometry compression. Contextual points are first selected from the reconstructed current frame or the reconstructed reference frame and are then fed into the WSFE module to obtain contextual features. The main difference is that, for reflectance compression, the contextual points also include the previously losslessly encoded reflectance values. The relative azimuth offset $\overline{\boldsymbol{\phi}}^{o}_{n,l}$ and the laser-ID vector $\boldsymbol{l}$ are fed into learnable embedding layers to provide positional and categorical information. Since $\overline{\boldsymbol{r}}_{n,l}$ represents the measurement range and $\overline{\boldsymbol{\theta}}_{n,l}$ is related to the incidence angle, both are relevant to reflectance modelling. Thus, $\overline{\boldsymbol{\theta}}_{n,l}$, $\overline{\boldsymbol{r}}_{n,l}$, and the contextual reflectance values $\overline{\boldsymbol{a}}_{n,l}$ are jointly input into a 1D convolution layer.

For PCA-based surface-parameter extraction, as shown in Fig. 5, we construct a neighboring point set from the reconstructed predictive trees $\overline{\boldsymbol{T}}^{g}_{n,l-1,M}$, $\overline{\boldsymbol{T}}^{g}_{n,l,M}$, and $\overline{\boldsymbol{T}}^{g}_{n,l+1,M}$ in $\overline{\mathcal{T}}^{g}_{n,M}$. From $\overline{\boldsymbol{T}}^{g}_{n,l,M}$, we select the points $\{\overline{\boldsymbol{p}}_{n,l,v}\}_{v=i-\nu+1}^{i+\nu}$. From the adjacent trees $\overline{\boldsymbol{T}}^{g}_{n,l+1,M}$ and $\overline{\boldsymbol{T}}^{g}_{n,l-1,M}$, we locate the points whose azimuth angles are closest to $\overline{\phi}_{n,l,i}$ and select their surrounding points. These selected points are concatenated to form the neighboring point set $\mathcal{N}_i$, which is used both for PCA-based surface-parameter extraction and for edge-convolution-based local topological feature extraction.

Then, we convert the points in $\mathcal{N}_i$ into the Cartesian coordinate system. We then mean-center these points and compute their covariance matrix. Eigenvalue decomposition of the covariance matrix gives the sorted eigenvalues $\lambda_1 \geq \lambda_2 \geq \lambda_3 \geq 0$ and their corresponding orthogonal eigenvectors $\boldsymbol{v}_1$, $\boldsymbol{v}_2$, and $\boldsymbol{v}_3$. The eigenvector $\boldsymbol{v}_3$ corresponding to the smallest eigenvalue is used as the estimated surface normal. Based on the eigenvalue spectrum, we derive four surface parameters: curvature ${f}_{\mathrm{cur}}=\lambda_3/(\lambda_1+\lambda_2+\lambda_3)$, linearity $f_{\mathrm{lin}}=(\lambda_1-\lambda_2)/\lambda_1$, planarity $f_{\mathrm{plan}}=(\lambda_2-\lambda_3)/\lambda_1$, and the estimated surface normal $\boldsymbol{f}_{\mathrm{nor}}=\boldsymbol{v}_3$ \cite{15}.

Edge convolution is used to capture latent local topological features within $\mathcal{N}_i$. First, the relative displacement between each neighboring point in $\mathcal{N}_i$ and the center point $\overline{\boldsymbol{p}}_{n,l,i}$ is computed, transforming the absolute coordinates into a local coordinate system. These relative displacements are then fed into an MLP to learn high-dimensional representations of local edge relationships. A max-pooling operation is applied to extract the most informative topological feature, denoted by $\boldsymbol{f}_{\mathrm{topo}}$. Finally, $\boldsymbol{f}_{\mathrm{topo}}$ is concatenated with the surface parameters $(f_{\mathrm{cur}}, f_{\mathrm{lin}}, f_{\mathrm{plan}}, \boldsymbol{f}_{\mathrm{nor}})$ to form the surface-property feature $\boldsymbol{f}_{\mathrm{surf}}$.

\textbf{Softmax-based entropy model.} Reflectance values are discrete integers within a limited range. For example, they range from 0 to 99 in \textit{SemanticKITTI} and from 0 to 254 in \textit{Ford}. Therefore, we use a softmax-based entropy model to estimate the probability distribution of each reflectance value. The contextual feature $\boldsymbol{f}_{\mathrm{ctx}}$ and the surface-property feature $\boldsymbol{f}_{\mathrm{surf}}$ are first concatenated. The concatenated feature is then processed by an MLP, whose output is passed through a softmax layer to produce the discrete probability distribution $q_{n,l,i}$. This distribution is used for entropy coding of the reflectance value $a_{n,l,i}$.

\textbf{Decoding.} At the decoder, the same modules are used for neighboring point selection, feature extraction, and probability estimation. The decoder estimates the same probability distribution $q_{n,l,i}$ and uses it to entropy decode $a_{n,l,i}$ from the bitstream.

\textbf{Training.} We train the proposed reflectance codec using the NLL loss:
\begin{equation}
\mathcal{L}_{\mathrm{NLL}} = -\sum_{i=1}^{N}\log q_{n,l,i}(a_{n,l,i}).
\end{equation}

\section{Experimental results}
\subsection{Datasets}
We conducted experiments on the following datasets.
\begin{itemize}
    \item \textbf{\textit{SemanticKITTI}} \cite{16} contains 43,552 LiDAR point clouds captured in diverse scenes, including urban, rural, and highway environments. Following the default partitioning scheme, sequences 00–10 were used for training, while sequences 11–21 were used for testing.
    \item \textbf{\textit{Ford}} \cite{17} is used in MPEG point cloud compression standardization. As specified in the MPEG Common Test Conditions (CTC) \cite{63}, we used sequence 01 of \textit{Ford} for training and sequences 02 and 03 for testing.
    {\item \textbf{\textit{nuScenes}} \cite{61} is a widely adopted LiDAR point cloud dataset in autonomous driving research. For our experiments, we sampled 3,000 frames for training and reserved 500 for testing.}
    {\item \textbf{\textit{LiDAR-CS}} \cite{62} comprises large-scale point clouds derived from diverse and realistic autonomous driving scenarios. Similarly, we used 3,000 frames for training and 500 for testing. Since this dataset does not provide valid reflectance information (all reflectance values are set to 1), it is used only for geometry compression evaluation.}
\end{itemize}

\vspace{-0.3cm}
\subsection{Implementation Details}
We implemented the proposed geometry and the reflectance codecs in PyTorch. Both codecs were trained for 50 epochs with a batch size of 256, using the Adam optimizer and a learning rate of $1\times10^{-4}$. 

For both codecs, the PSNR threshold for contextual points selection was manually set to 35 dB, and the number of contextual points was fixed at 32 ($\xi=16$) to facilitate DWT processing. With this setting, the DWT decomposition level was set to $J=4$ \cite{60}. The GMM used seven mixture components. The number of neighboring points used in the RFE module was set to $\nu=40$.

All experiments were conducted on a server equipped with an Intel(R) Xeon(R) Gold 6148 CPU and an NVIDIA GeForce RTX 4090 GPU with 24 GB of memory. To enhance encoding efficiency, each predictive tree was divided into groups of 400 points, which were compressed in parallel.

\vspace{-0.2cm}
\subsection{Baselines}
For geometry compression, we compared the proposed method with the octree-based methods TopNet \cite{46}, SCP-EHEM \cite{10}, EHEM \cite{43}, OctAttention \cite{42}, the voxel-based method Unicorn \cite{39}, and the predictive tree-based method Inter-LPCM \cite{12}. We also compared our method with the G-PCC reference software TMC13 v31.0 \cite{18}. For the \textit{Ford} dataset, we used G-PCC PredGeom in inter-frame mode, following the MPEG test conditions. For \textit{SemanticKITTI}, \textit{nuScenes} and \textit{LiDAR-CS}, official calibration parameters required by PredGeom are not available. Therefore, following \cite{10}\cite{43}, we used G-PCC lossless octree coding as the anchor, with octree depths ranging from 10 to 15.

For reflectance compression, we compared the proposed method with two representative learning-based methods, Unicorn \cite{13} and HK-PCRC \cite{14}, and with the G-PCC attribute coding tools RAHT \cite{7} and PLT \cite{8}. These baseline methods use lossless reflectance compression conditioned on lossless geometry. In contrast, our method supports lossless reflectance compression conditioned on either lossless or lossy reconstructed geometry. Therefore, we report the performance of the proposed reflectance codec under both geometry conditions.

\vspace{-0.2cm} 
\subsection{Evaluation Metrics}
The compression rate is reported in bits per input point (bpip). Geometry reconstruction quality is evaluated using point-to-point PSNR (D1) and point-to-plane PSNR (D2), computed using the MPEG reference tool $PC_{error}$ \cite{59}. The RD performance of reconstructed geometry is further measured using BD-rate \cite{63}. As reflectance is compressed losslessly, bpip is used to evaluate its compression rate.

We also use downstream perception tasks to assess the practical impact of compression. For semantic segmentation, we use RandLA-Net \cite{64}. Since the compared methods may remove points, their reconstructed point clouds do not satisfy the \textit{SemanticKITTI} API \cite{16} requirements for mean intersection-over-union (mIoU) evaluation. Therefore, we provide a visual comparison of segmentation results. For vehicle detection, we use Voxel R-CNN \cite{65} and evaluate performance on reconstructed point clouds using average precision (AP) at an IoU threshold of 0.7.

\begin{figure*}[!t]\centering
  \includegraphics[width=18cm]{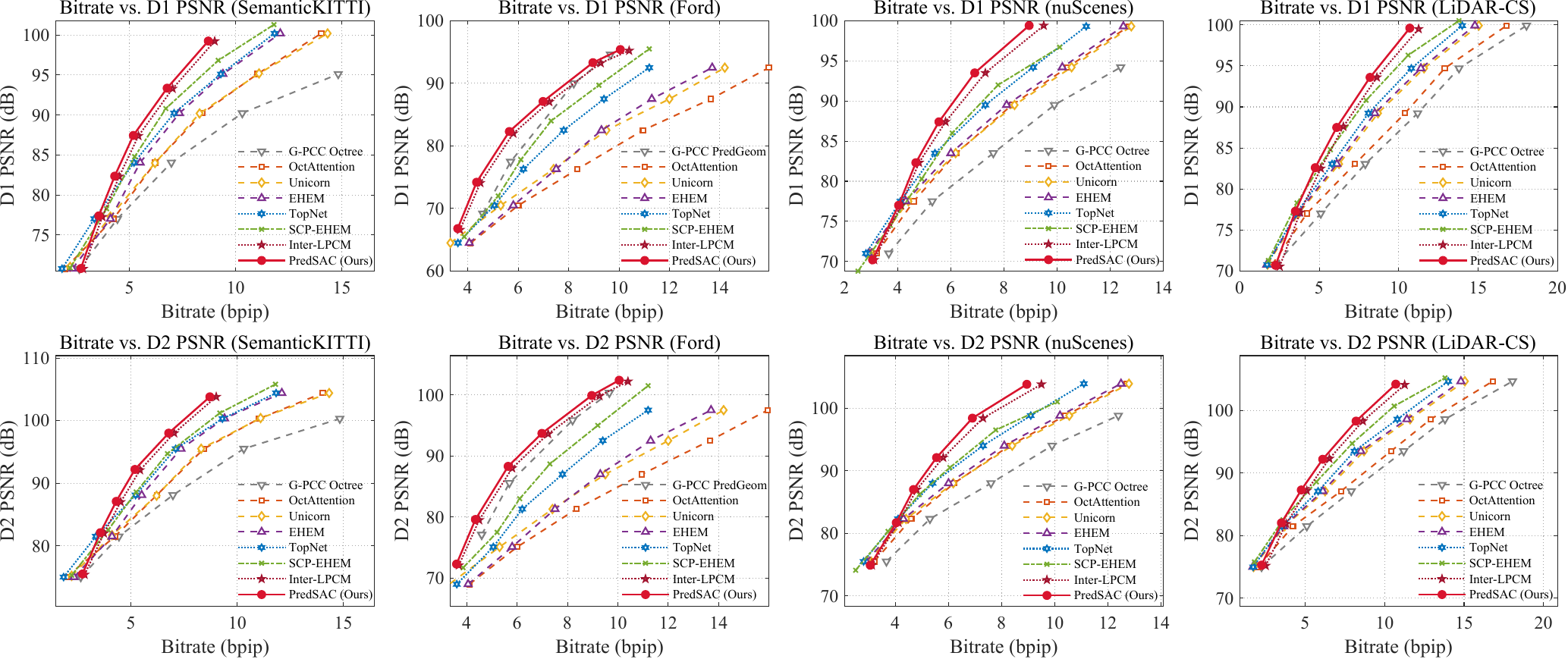}
  \vspace{-0.1cm}
  \caption{RD performance of the PredSAC and the baselines on the \textit{SemanticKITTI}, \textit{Ford}, \textit{nuScenes} and \textit{LiDAR-CS} datasets.}
  \label{fig6}
  \vspace{-0.4cm}
\end{figure*}

\vspace{-0.2cm} 
\begin{table*}
\centering
\caption{BITRATES FOR PREDSAC AND OTHER METHODS IN LOSSLESS REFLECTANCE COMPRESSION. Negative percentages indicate lower bitrate for PredSAC with lossless geometry than the compared method.}
\label{tab:reflectance_rate}
\begin{tabular}{lccccccccc}
\toprule
& & 
\makecell{PredSAC \\ (Lossless Geometry)} & 
\makecell{PredSAC \\ (Lossy Geometry)} & 
Unicorn & 
HK-PCRC & 
{RAHT } & 
{PLT}  \\
\midrule
\multirow{2}{*}{\textit{SemanticKITTI}} & Bitrate (bpip) & \textbf{3.82} & 3.88 & 4.39 & 4.80 & 5.21 & 5.02 \\
&Relative bitrate difference& - & -1.55\% & -12.98\%  & -20.42\% & -26.68\% & -23.90\% \\

\multirow{2}{*}{\textit{Ford}}  & Bitrate (bpip) &\textbf{4.46} & 4.54 & 4.72 & 4.97 & 5.02 & 4.89 \\
&Relative bitrate difference &-&-1.76\% & -5.51\% & -10.25\% & -11.16\% & -8.79\%  \\

\multirow{2}{*}{\textit{nuScenes}}  & Bitrate (bpip) &\textbf{2.64} & 2.71 & - & - & 3.87 & 3.51 \\
&Relative bitrate difference &-&-2.5\% & - & - & -31.7\%  & -24.8\%  \\

\bottomrule
\end{tabular}
\vspace{-0.4cm}
\end{table*}

\subsection{Geometry RD performance}
The proposed geometry codec outperformed all baselines across all bitrates on the \textit{Ford} dataset, as shown in Fig. 6. On the other datasets, it significantly outperformed all baselines from rate point $r03$ onward. As summarized in Table V in the supplementary material, PredSAC achieved the best BD-rate performance among all compared methods for geometry compression.

The performance gain was larger on \textit{Ford} than on other datasets. This can be attributed to the calibration parameters provided in the G-PCC configuration files, which allowed more accurate predictive tree construction. The gain also became more pronounced at higher bitrates. This is because the proposed codec relied on previously reconstructed points for prediction. At lower bitrates, stronger distortion in these reconstructed points reduced prediction accuracy.

\vspace{-0.3cm}
\subsection{Reflectance compression performance}
In terms of reflectance compression, the proposed reflectance codec outperformed all baselines (Table~\ref{tab:reflectance_rate}). Although PredSAC uses lossy geometry compression, it preserved the number of points and maintained the predictive tree structure. This allowed reflectance to be compressed losslessly even when conditioned on lossy reconstructed geometry. When using reconstructed geometry at bitrate level $r06$, the highest bitrate in Fig. 6, the proposed method with lossy geometry still outperformed baselines that used lossless geometry. This shows that the proposed reflectance model was robust to geometric reconstruction errors and remained effective even when the geometry was lossy.

\subsection{Summary of the Supplementary Material}
Due to space limitations, additional results, including perception-task evaluations, complexity analysis, visual comparisons of reconstructed point clouds, and ablation studies, are provided in the supplementary material. In the perception-task evaluations, the proposed method maintained more accurate semantic segmentation results at low bitrates and achieved strong vehicle detection performance. This is mainly because it preserved the original number of points at low bitrates and provided higher reconstruction quality at medium and high bitrates. The complexity analysis shows that PredSAC maintained a runtime comparable to other deep learning-based geometry compression methods while achieving better RD performance. The ablation studies validate the effectiveness of the proposed WSFE and RFE modules and show that the selected parameters, including the number of contextual or neighboring points and the number of GMM components, are appropriate for the proposed framework.

\section{Conclusion}
We introduced PredSAC, a predictive tree-based framework for joint geometry and reflectance compression of LiDAR point clouds. Our main contribution is to move predictive tree-based coding beyond purely spatial-domain modelling by introducing spectral-aware and surface-aware probability estimation. For geometry compression, the proposed WSFE module uses wavelet-domain information from contextual points to improve coordinate prediction and residual entropy modelling. For reflectance compression, we designed a context- and region-aware codec that combines WSFE-based contextual features with RFE-based surface properties derived from reconstructed geometry, enabling more accurate reflectance probability estimation. Experiments show that PredSAC improves compression performance over G-PCC TMC13 v31.0 and representative learning-based methods. The results also show that the proposed reflectance codec is effective even when conditioned on lossy reconstructed geometry because PredSAC preserves the number of points and the predictive tree structure. Perception experiments further indicate that this property is important for downstream tasks: compared with methods that lose points at low bitrates, PredSAC better preserves semantic segmentation quality and achieves competitive or superior vehicle detection performance at lower bitrates. These findings confirm that spectral-aware geometry prediction and surface-aware reflectance modelling are effective for LiDAR point cloud compression and can improve both coding efficiency and task-oriented reconstruction quality.

\newpage

\vfill


\begin{thebibliography}{1}
\bibliographystyle{IEEEtran}

\bibitem{1}
S. Wang and M. Liu, ``Point Cloud Compression with Range Image-Based Entropy Model for Autonomous Driving," in \textit{Proc. of the European Conference on Computer Vision}, Tel Aviv, Israel, 2022, pp. 323-340.

\bibitem{2}
Z. Liu, A. Amini, S. Zhu, S. Karaman, S. Han and D. L. Rus, ``Efficient and Robust LiDAR-Based End-to-End Navigation," in \textit{Proc. of the IEEE International Conference on Robotics and Automation}, Xi'an, China, 2021, pp. 13247-13254.

\bibitem{3}
S. Yi, S. Worrall and E. Nebot, ``Geographical Map Registration and Fusion of Lidar-Aerial Orthoimagery in GIS," in \textit{Proc. of the IEEE Intelligent Transportation Systems Conference}, Auckland, New Zealand, 2019, pp. 128-134.

\bibitem{4}
S. Schwarz, M. Preda, V. Baroncini, M. Budagavi, P. Cesar, P. A. Chou, R. A. Cohen, M. Krivoku´ca, S. Lasserre, Z. Li, J. Llach, K. Mammou, R. Mekuria, O. Nakagami, E. Siahaan, A. Tabatabai, A. M. Tourapis, and V. Zakharchenko, ``Emerging MPEG standards for point cloud compression,'' \textit{IEEE Journal on Emerging and Selected Topics in Circuits and Systems}, vol. 9, no. 1, pp. 133-148, Mar. 2019.

\bibitem{5}
R. Schnabel and R. Klein, ``Octree-based Point-Cloud Compression,'' \textit{Symposium on Point Based Graphics}, Boston, Massachusetts, USA, 2006, pp. 111-120.

\bibitem{6}
MPEG 3D Graphics Coding and Haptics Coding, “Predictive Geometry Coding," in \textit{ISO/IEC ITCI/SC29/WG1I MPEG output document m51012}, Macau, Oct. 2019.

\bibitem{7}
R. L. de Queiroz and P. A. Chou, ``Compression of 3D Point Clouds Using a Region-Adaptive Hierarchical Transform," \textit{IEEE Transactions on Image Processing}, vol. 25, no. 8, pp. 3947-3956, Aug. 2016.

\bibitem{8}
K. Mammou, A. Tourapis, J. Kim, F. Robinet, V. Valentin, and Y. Su, ``Lifting scheme for lossy attribute encoding in TMC1", in \textit{ISO/IEC JTC1/SC29/WG11 m42640}, San Diego, CA, US, 2018.

\bibitem{9}
H. Liu, H. Yuan, Q. Liu, J. Hou, and J. Liu, ``A Comprehensive Study and Comparison of Core Technologies for MPEG 3-D Point Cloud Compression,'' \textit{IEEE Transactions on Broadcasting}, vol. 66, no. 3, pp. 701-717, Dec. 2020.

\bibitem{10}
A. Luo, L. Song, K. Nonaka, K. Unno, H. Sun, M. Goto, and J. Katto, ``SCP: Spherical-Coordinate-Based Learned Point Cloud Compression,'' in \textit{Proc. of the AAAI Conference on Artificial Intelligence}, Vancouver, Canada, 2024, pp. 3954-3962.

\bibitem{11}
C. Sun, H. Yuan, S. Jiang, D. Ai, W. Zhang, R. Hamzaoui, ``LPCM: Learning-based Predictive Coding for LiDAR Point Cloud Compression,'' arXiv preprint arXiv:2505.20059.

\bibitem{12}
C. Sun, H. Yuan, S. Jiang, C. Tian, G. Zhang, R. Hamzaoui, ``Inter-LPCM: Learning-based Inter-Frame Predictive Coding for LiDAR Point Cloud Compression,'' arXiv preprint arXiv:2605.18006.


\bibitem{13}
J. Wang, R. Xue, J. Li, D. Ding, Y. Lin and Z. Ma, ``A Versatile Point Cloud Compressor Using Universal Multiscale Conditional Coding – Part II: Attribute," \textit{IEEE Transactions on Pattern Analysis and Machine Intelligence}, vol. 47, no. 1, pp. 252-268, Jan. 2025. 

\bibitem{14}
L. Hou, T. Fan, Y. Xu and Z. Li, ``Lossless LiDAR Point Cloud Reflectance Compression With a Deep Hierarchical KNN Context Model," \textit{IEEE Transactions on Multimedia}, vol. 27, pp. 5439-5451, 2025.

\bibitem{15}
M. Weinmann, S. Urban, S. Hinz, B. Jutzi, and C. Mallet, “Distinctive 2D and 3D features for automated large-scale scene analysis in urban areas,” \textit{Computers \& Graphics}, vol. 49, pp. 47–57, Jun. 2015.

\bibitem{16}
J. Behley, M. Garbade, A. Milioto, J. Quenzel, S. Behnke, C. Stachniss, and J. Gall, ``\textit{SemanticKITTI}: A Dataset for Semantic Scene Understanding of LiDAR Sequences,'' in \textit{Proc. of the IEEE/CVF International Conference on Computer Vision}, Seoul, Korea, 2019, pp. 9297-9307.

\bibitem{17}
G. Pandey, J. R. McBride, and R. M. Eustice, “\textit{Ford} campus vision and lidar data set,” \textit{The International Journal of Robotics Research}, vol. 30, no. 13, pp. 1543–1552, Mar. 2011.

\bibitem{18}
MPEG 3D Graphics Coding and Haptics Coding, ``Enhanced G-PCC Test Model v31,'' \textit{ISO/IEC JTC 1/SC 29/WG7 N01232 output document}, Macau, Jul. 2025.

\bibitem{19}
MPEG 3D Graphics Coding and Haptics Coding, “Enhanced G-PCC codec description,” in \textit{ISO/IEC JTC1/SC29/WG07 MPEG output document N01014}, Online, Nov. 2024.

\bibitem{20}
MPEG 3D Graphics Coding and Haptics Coding, ``Report on Triangle soup,'' \textit{ISO/IEC JTC1/SC29/WG7 m58005}, Macau, Oct. 2021.

\bibitem{21}
MPEG 3D Graphics Coding and Haptics Coding, ``Description of Exploration Experiment 13.67 on dynamic OBUF,'' \textit{ISO/IECJTC1/SC29/WG7 MPEG input document N559}, Macau, Jan. 2023.

\bibitem{22}
MPEG 3D Graphics Coding and Haptics Coding, “Predictive geometry angular mode using spherical LiDAR data input," in \textit{ISO/IEC ITCI/SC29/WG1I MPEG output document m55361}, Macau, Oct. 2020.

\bibitem{23}
MPEG 3D Graphics Coding and Haptics Coding, ``G-PCC Performance Review,'' \textit{ISO/IEC JTC 1/SC29/WG7 MPEG input document M72237}, Macau, Apr. 2025.

\bibitem{24}
Y. Yu, W. Zhang, G. Li and F. Yang, “A Regularized Projection-Based Geometry Compression Scheme for LiDAR Point Cloud," \textit{IEEE Transactions on Circuits and Systems for Video Technology}, vol. 33, no. 3, pp. 1427-1437, Mar. 2023. 

\bibitem{25}
D. E. O. Tzamarias, K. Chow, I. Blanes and J. Serra-Sagristà, "Fast Run-Length Compression of Point Cloud Geometry," \textit{IEEE Transactions on Image Processing}, vol. 31, pp. 4490-4501, 2022.

\bibitem{26}
D. Li, K. Ma, J. Wang and G. Li, "Hierarchical Prior-Based Super Resolution for Point Cloud Geometry Compression," \textit{IEEE Transactions on Image Processing}, vol. 33, pp. 1965-1976, 2024.

\bibitem{27}
 T. Huang and Y. Liu, ``3D Point Cloud Geometry Compression on Deep Learning,'' in \textit{Proc. of the ACM International Conference on Multimedia}, Nice, France, 2019, pp. 890–898.

\bibitem{28}
 M. Quach, G. Valenzise, and F. Dufaux, ``Learning Convolutional Transforms for Lossy Point Cloud Geometry Compression,'' in \textit{Proc. of the IEEE International Conference on Image Processing}, Taipei, China, 2019, pp. 4320-4324.

\bibitem{29}
W. Zhu, Y. Xu, D. Ding, Z. Ma, and M. Nilsson, ``Lossy Point Cloud Geometry Compression via Region-Wise Processing,'' \textit{IEEE Transactions on Circuits and Systems for Video Technology}, vol. 31, no. 12, pp. 4575-4589, Aug. 2021.

\bibitem{30}
J. Wang, D. Ding, Z. Li, and Z. Ma, ``Multiscale Point Cloud Geometry Compression,'' in \textit{Proc. of the Data Compression Conference}, Online, 2021, pp. 73-82.

\bibitem{31}
J. Wang, H. Zhu, H. Liu, and Z. Ma, ``Lossy Point Cloud Geometry Compression via End-to-End Learning,'' \textit{IEEE Transactions on Circuits and Systems for Video Technology}, vol. 31, no. 12, pp. 4909-4923, Jan. 2021.

\bibitem{32}
L. Gao, T. Fan, J. Wan, Y. Xu, J. Sun, and Z. Ma, ``Point Cloud Geometry Compression Via Neural Graph Sampling,'' in \textit{Proc. of the IEEE International Conference on Image Processing}, Anchorage, AK, USA, 2021, pp. 3373-3377.

\bibitem{33}
X. Wu, P. Zhang, M. Wang, P. Chen, S. Wang and S. Kwong, “Geometric Prior Based Deep Human Point Cloud Geometry Compression," \textit{IEEE Transactions on Circuits and Systems for Video Technology}, vol. 34, no. 9, pp. 8794-8807, Sept. 2024.

\bibitem{34}
A. Akhtar, Z. Li and G. Van der Auwera, “Inter-Frame Compression for Dynamic Point Cloud Geometry Coding," \textit{IEEE Transactions on Image Processing}, vol. 33, pp. 584-594, Jan. 2024.

\bibitem{35}
D. T. Nguyen and A. Kaup, ``Lossless Point Cloud Geometry and Attribute Compression Using a Learned Conditional Probability Model,'' \textit{IEEE Transactions on Circuits and Systems for Video Technology}, vol. 33, no. 8, pp. 4337-4348, Jan. 2023.

\bibitem{36}
D. T. Nguyen, M. Quach, G. Valenzise, and P. Duhamel, ``Multiscale deep context modeling for lossless point cloud geometry compression,'' in \textit{Proc. of the IEEE International Conference on Multimedia and Expo Workshops}, Shenzhen, China, 2021, pp. 1-6.

\bibitem{37}
T. Fan, L. Gao, Y. Xu, D. Wang, and Z. Li, ``Multiscale Latent-Guided Entropy Model for LiDAR Point Cloud Compression,'' \textit{IEEE Transactions on Circuits and Systems for Video Technology}, vol. 33, no. 12, pp. 7857-7869, May. 2023.

\bibitem{38}
J. Wang, D. Ding, Z. Li, X. Feng, C. Cao, and Z. Ma, ``Sparse Tensor-Based Multiscale Representation for Point Cloud Geometry Compression,'' \textit{IEEE Transactions on Pattern Analysis and Machine Intelligence}, vol. 45, no. 7, pp. 9055-9071, Jul. 2023.

\bibitem{39}
J. Wang, R. Xue, J. Li, D. Ding, Y. Lin and Z. Ma, “A Versatile Point Cloud Compressor Using Universal Multiscale Conditional Coding – Part I: Geometry," \textit{IEEE Transactions on Pattern Analysis and Machine Intelligence}, vol. 47, no. 1, pp. 269-287, Jan. 2025. 

\bibitem{40}
K. You, T. Chen, D. Ding, M. S. Asif and Z. Ma, "RENO: Real-Time Neural Compression for 3D LiDAR Point Clouds," in \textit{IEEE/CVF Conference on Computer Vision and Pattern Recognition}, Nashville, TN, USA, 2025, pp. 22172-22181.

\bibitem{41}
L. Huang, S. Wang, K. Wong, J. Liu, and R. Urtasun, ``OctSqueeze: Octree-Structured Entropy Model for LiDAR Compression,'' in \textit{Proc. of the IEEE/CVF Conference on Computer Vision and Pattern Recognition}, Seattle, Washington, USA, 2020, pp. 1313-1323. 

\bibitem{42}
C. Fu, G. Li, R. Song, W. Gao, and S. Liu, ``OctAttention: Octree-Based Large-Scale Contexts Model for Point Cloud Compression,'' in \textit{Proc. of the AAAI Conference on Artificial Intelligence}, online, 2022, pp. 625-633. 

\bibitem{43}
R. Song, C. Fu, S. Liu, and G. Li, ``Efficient Hierarchical Entropy Model for Learned Point Cloud Compression,'' in \textit{Proc. of the IEEE/CVF Conference on Computer Vision and Pattern Recognition}, Vancouver, Canada, 2023, pp. 14368-14377.

\bibitem{44}
C. Sun, H. Yuan, S. Li, X. Lu and R. Hamzaoui, ``Enhancing Context Models for Point Cloud Geometry Compression with Context Feature Residuals and Multi-Loss,'' \textit{IEEE Journal on Emerging and Selected Topics in Circuits and Systems}, vol. 14, no. 2, pp. 224-234, Jun. 2024.

\bibitem{45}
C. Sun, H. Yuan, X. Mao, X. Lu and R. Hamzaoui, “Enhancing Octree-Based Context Models for Point Cloud Geometry Compression With Attention-Based Child Node Number Prediction," \textit{IEEE Signal Processing Letters}, vol. 31, pp. 1835-1839, Jul. 2024.

\bibitem{46}
X. Wang, Y. Zhang, T. Liu, X. Liu, K. Xu, J. Wan, "TopNet: Transformer-Efficient Occupancy Prediction Network for Octree-Structured Point Cloud Geometry Compression," in \textit{Proc. of IEEE/CVF Conference on Computer Vision and Pattern Recognition}, Nashville, TN, USA, 2025, pp. 27305-27314.


\bibitem{47}
S. Biswas, J. Liu, K. Wong, S. Wang, and R. Urtasun, ``MuSCLE: Multi Sweep Compression of LiDAR using Deep Entropy Models,'' in \textit{Proc. of the Advances in Neural Information Processing Systems}, Palermo, Sicily, Italy, 2020, pp. 22170-22181.

\bibitem{48}
A. Luo, L. Song, K. Nonaka, J. Liu, K. Unno, K. Matsuzaki, H. Sun, and J. Katto, “MDLPCC: Misalignment-aware dynamic LiDAR point cloud compression,” \textit{J. Vis. Commun. Image Represent.}, vol. 110, p. 104481, 2025.

\bibitem{49}
M. Cui, Z, Yuyang, F. Mingjian, L. Junhua, L. Yehua Ling, X Jiahao, "GAEM: Graph-driven Attention-based Entropy Model for LiDAR Point Cloud Compression," \textit{IEEE Transactions on Circuits and Systems for Video Technology}, early access.

\bibitem{50}
S. Hochreiter and J. Schmidhuber, “Long Short-Term Memory,” \textit{Neural Computation}, vol. 9, no. 8, pp. 1735-1780, Nov. 1997. 

\bibitem{51}
Z. Wang, Y. Wei, H. Yuan, W. Zhang, and P. Li, “Rate-distortion optimized skip coding of region adaptive hierarchical transform coefficients for MPEG G-PCC,” \textit{IEEE Transactions on Circuits and Systems for Video Technology}, vol. 35, no. 3, pp. 2844-2853, Mar. 2025.

\bibitem{52}
T. Guo, H. Yuan, R. Hamzaoui, X. Wang, and L. Wang, “Dependence-based coarse-to-fine approach for reducing distortion accumulation in G-PCC attribute compression,” \textit{IEEE Transactions on Industrial Informatics}, vol.20, no. 9, pp. 11393-11403, Sep. 2024.


\bibitem{53}
T. Beemelmanns, Y. Tao, B. Lampe, L. Reiher, R. van Kempen, T. Woopen, and L. Eckstein, “3D point cloud compression with recurrent neural network and image compression methods,” in \textit{Proc. IEEE Intelligent Vehicles Symp} Aachen, Germany, Jun. 2022, pp. 345–351.

\bibitem{54}
T. Boutell, “PNG (Portable Network Graphics) Specification Version 1.0,” W3C Recommendation, Oct. 1996.

\bibitem{55}
X. Mao, H. Yuan, T. Guo, et al., “SPAC: Sampling-based progressive attribute compression for dense point clouds,” \textit{IEEE Transactions on Image Processing}, vol. 34, pp. 2939-2953, May 2025.


\bibitem{56}
J. Zhu, K. You, et al., “Efficient LiDAR reflectance compression via scanning serialization,” in \textit{Proceedings of the International Conference on Machine Learning}, Vancouver, Canada, Jul. 2025, pp. 80330–80346.

\bibitem{57}
V. Sze and M. Budagavi, “High Throughput CABAC Entropy Coding in HEVC," \textit{IEEE Transactions on Circuits and Systems for Video Technology}, vol. 22, no. 12, pp. 1778-1791, Dec. 2012.

\bibitem{58}
T. Baltrušaitis, C. Ahuja, and L.-P. Morency, "Multimodal machine learning: A survey and taxonomy," \textit{IEEE Trans. Pattern Anal. Mach. Intell.}, vol. 41, no. 2, pp. 423–443, Feb. 2019.

\bibitem{59}
MPEG 3D Graphics Coding and Haptics Coding, ``Updates and Integration of Evaluation Metric Software for PCC,'' \textit{ISO/IECJTC1/SC29/WG11 MPEG input document M40522}, Macau, Apr. 2017.

\bibitem{60}
D. B. Percival and A. T. Walden, “Wavelet Methods for Time Series Analysis", vol. 4. Cambridge, U.K.: Cambridge University Press, 2000.

\bibitem{61}
H. Caesar et al., "nuScenes: A Multimodal Dataset for Autonomous Driving," in \textit{Proc. of IEEE/CVF Conference on Computer Vision and Pattern Recognition}, Seattle, WA, USA, 2020.

\bibitem{62}
J. Fang, D. Zhou, J. Zhao, C. Tang, C.-Z. Xu, and L. Zhang, "LiDAR-CS Dataset: LiDAR Point Cloud Dataset with Cross-Sensors for 3D Object Detection," in \textit{Proc. of IEEE International Conference on Robotics and Automation }, Yokohama, Japan, 2024.

\bibitem{63}
MPEG Coding for 3D Graphics and Haptics, “Enhanced G-PCC performance evaluation and anchor results,” in \textit{ISO/IEC JTC1/SC29/WG07 MPEG output document N01233}, Online, Jun. 2025.

\bibitem{64}
Q. Hu, B. Yang, L. Xie, S. Rosa, Y. Guo, Z. Wang, N. Trigoni, and A. Markham, “Randla-net: Efficient semantic segmentation of large scale point clouds,” in \textit{Proc. of the IEEE/CVF Conference on Computer Vision and Pattern Recognition},, Seattle, WA, USA, Jun. 2020, pp. 11108–11117.

\bibitem{65}
J. Deng, S. Shi, P. Li, W. Zhou, Y. Zhang, and H. Li, “Voxel R-CNN: Towards High Performance Voxel-based 3D Object Detection”, in \textit{Proc. of the AAAI Conference on Artificial Intelligence}, online, 2021, pp. 3954-3962.
\end{thebibliography}
\end{document}